%% file: OFC2027_e2e.tex
\documentclass[letterpaper,10pt]{article}
\usepackage{opticameet3}
\usepackage{amsmath,amssymb,graphicx,xcolor,tikz}
\usetikzlibrary{arrows.meta,positioning,calc}
\usepackage[hidelinks,bookmarks=false]{hyperref}
\newcommand\authormark[1]{\textsuperscript{#1}}
\copyrightyear{2027}
\begin{document}
\title{End-to-End Optimization of Direct-Detection Optical Systems}
\vspace{-3ex}
\author{Dario Cellini,\authormark{1,*} Stella Civelli,\authormark{1,2}
Ramin Solaimani,\authormark{3} Luca Pot\`i,\authormark{3} Enrico Forestieri,\authormark{1,3} Fabio Cavaliere,\authormark{4} and Marco Secondini\authormark{1,3}}
\address{\authormark{1}TeCIP Institute, Scuola Superiore Sant'Anna, Via G. Moruzzi 1, 56124 Pisa, Italy\\
\authormark{2}IEIIT, Consiglio Nazionale delle Ricerche, Via G. Caruso 16, 56122 Pisa, Italy\\
\authormark{3}PNTLab, Consorzio Nazionale Interuniversitario per le Telecomunicazioni, Via G. Moruzzi 1, 56124 Pisa, Italy\\
\authormark{4}Ericsson Research, Via G. Moruzzi 1, 56124 Pisa, Italy}
\vspace{-1mm}
\email{\authormark{*}dario.cellini@santannapisa.it} 


\vspace{-6mm}
\begin{abstract}

End-to-end optimization autonomously discovers unipolar and bipolar signaling for unamplified and amplified optical links, respectively, with a common direct-detection receiver architecture. Joint TX–RX learning improves resilience to dispersion and bandwidth limitations, while enabling low-complexity lookup-table and decision-tree implementations.


\end{abstract}
\vspace{-1mm}

\section{Introduction}
\vspace{-1.5ex}

Direct-detection (DD) optical systems offer a favorable balance between cost, power consumption, and complexity, making them attractive for short-reach data-center interconnects and optical access networks~\cite{agrell2024,che2024,houtsma2024}. They commonly employ intensity modulation (IM/DD), but receiver thermal noise can limit sensitivity at high link attenuation. Optical preamplification improves sensitivity, extending DD applicability to links with substantial attenuation and limited chromatic dispersion, including certain passive optical network configurations~\cite{houtsma2024} and  optical satellite links \cite{agrell2024}. In amplified systems, however, amplified spontaneous emission (ASE) introduces signal-dependent beat noise, substantially changing signal optimization. Effective solutions can thus depart from conventional IM/DD and include bipolar pulse amplitude modulation (BPAM), which also encodes information in the symbol sign, recovered after DD through oversampling and appropriate processing \cite{secondini}.


DD performance is further constrained by limited transmitter (TX) and receiver (RX) bandwidth, chromatic dispersion, the nonlinear responses of the Mach--Zehnder modulator (MZM) and square-law photodiode (PD), and finite digital-to-analog and analog-to-digital converter (DAC and ADC) resolution. The preferred transmitted waveform and RX processing therefore depend strongly on the noise regime, dispersion, bandwidth, and converter resolution, motivating joint optimization of TX and RX digital signal processing (DSP).

End-to-end (E2E) learning enables this joint optimization by training TX and RX neural networks (NNs) through a differentiable channel model~\cite{karanov,minelli}, which can be a learned digital surrogate when direct differentiation through the target system is unavailable. NN and lookup-table receivers, TX pre-distortion, and E2E learning were recently compared for short-reach IM/DD links in~\cite{poti}, within the framework described in~\cite{poti_arxiv}.

In this work, we investigate E2E optimization of DD optical systems through simulations in both thermal-noise-limited and optical-noise-limited regimes. We consider moderate chromatic dispersion, reduced device bandwidths, and finite DAC and ADC resolution, examining how joint TX and RX optimization adapts to these constraints. Notably, E2E optimization autonomously selects between unipolar and bipolar signaling depending on the noise regime. We also investigate low-complexity implementations of the learned processing, connecting E2E optimization with practical transceiver designs based, e.g., on lookup tables (LUTs) and decision trees.

\vspace{-2mm}
\section{System description}
\vspace{-1.5ex}

\begin{figure}[t]
	\centering
	\input{method_figure.tex}
	\vspace{-8mm}
	\caption{System model and E2E optimization through a digital surrogate.}
	\label{fig:method}
	\vspace{-4mm}
\end{figure}
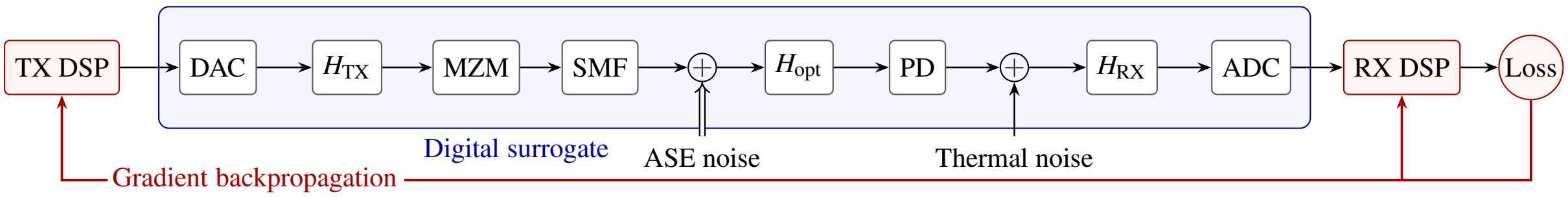

The system, schematically depicted in Fig.~\ref{fig:method}, comprises a TX DSP, a 6-bit DAC operating at 2 samples per symbol, an MZM with 30-dB extinction ratio, single-mode fiber (SMF), a photodiode (PD), a 6-bit ADC, and an RX DSP. It operates at symbol rate $R_s$, encoding 2 bits per symbol for a bit rate $R_b=2R_s$. The bandwidth limitations of the DAC and MZM are modeled by a Gaussian filter $H_{\mathrm{TX}}$ with a 3-dB bandwidth $B_{\mathrm{TX}}=0.5R_s$ or $0.25R_s$, while those of the photodiode and ADC are represented by a Gaussian filter $H_{\mathrm{RX}}$ with $B_{\mathrm{RX}}=0.5R_s$. 
Fiber propagation accounts for chromatic dispersion, quantified by the dimensionless chromatic dispersion index $\gamma=-2\beta_2 R_b^2 L$, where $\beta_2$ is the group-velocity dispersion coefficient and $L$ the fiber length \cite{secondini}.
In the unamplified case, electrical noise is added after the photodiode, and the ADC operates at 1 sample per symbol; in the amplified case, optical noise is added before the photodiode, an additional fourth-order super-Gaussian optical filter with a 3-dB optical bandwidth of $1.5R_s$ is included, and the ADC operates at 2 samples per symbol. 

In the benchmark configurations, the TX DSP implements PAM-4 with equally spaced intensity levels in the unamplified case, and BPAM-4 \cite{secondini} in the amplified case, with one bit mapped to the amplitude and one bit differentially encoded through sign changes. For PAM-4, the RX DSP employs a 23-tap linear feed-forward equalizer (FFE) followed by three-threshold detection; for BPAM-4, it employs two 23-tap linear FFEs, each followed by single-threshold detection for the amplitude and sign bits, respectively. The number of taps is chosen such that further increases yield no performance improvement in any of the considered scenarios, and the tap coefficients are optimized using linear least squares.

The E2E design follows a three-step procedure \cite{poti_arxiv}. First, a differentiable digital surrogate is trained to emulate the analog chain, with DAC and ADC quantization handled using a straight-through approximation. Second, the TX and RX DSP blocks are replaced by NNs and jointly optimized as an autoencoder. At each symbol time, the TX NN processes 10 input bits from five consecutive symbols centered on the current symbol and generates two samples. It comprises a single hidden layer of 16 leaky-ReLU neurons and scaled arctangent output activations that limit the output magnitude to 0.6 times the MZM  $V_{\pi}$ voltage. Each RX NN processes a context window of 11 samples through three hidden layers of 32, 64, and 16 leaky-ReLU neurons, followed by sigmoid outputs. PAM-4 uses a single NN with two outputs, one per bit, and a window centered on the current symbol. BPAM-4 uses two single-output NNs: one detects amplitude bits using a window centered on the pulse, while the other detects sign bits using a window centered on the crossing between adjacent pulses. The TX and RX NNs are jointly trained using the Adam optimizer to minimize the binary cross-entropy between transmitted bits and RX outputs, with gradients backpropagated through the frozen digital surrogate. Training is performed at a fixed SNR per symbol, 19~dB in the thermal-noise and 17~dB in the ASE-noise
regime, both measured at the respective noise injection point. As an intermediate benchmark, RX-only optimization retains the conventional PAM-4 or BPAM-4 transmitter and trains only the RX NNs, eliminating the need for a digital surrogate to backpropagate the gradient. 

Finally, DSP simplification is achieved by replacing the optimized NNs with structures requiring no additions or multiplications at inference. Considering the DAC quantization, the TX NN is equivalently implemented by a LUT with 1024 entries, each storing two 6-bit samples, for a total memory of $\approx12$~kbit. The RX NNs, whose input space makes LUT implementation impractical, are replaced by decision trees (DTs) trained using the classification and regression tree algorithm with the Gini impurity splitting criterion on received samples labeled with the corresponding transmitted bits, while keeping the optimized TX DSP frozen. 
Each DT has about 2000 nodes and an average depth below 9, requiring on average 9 comparisons and 12~kbit of memory ~\cite{poti_arxiv}. In the following, the implementation based on E2E optimized NNs is indicated as E2E-NN, while that based on optimized LUTs and DTs as E2E-LUT-DT.

\begin{figure}[t]
	\centering
	\includegraphics[width=\linewidth]{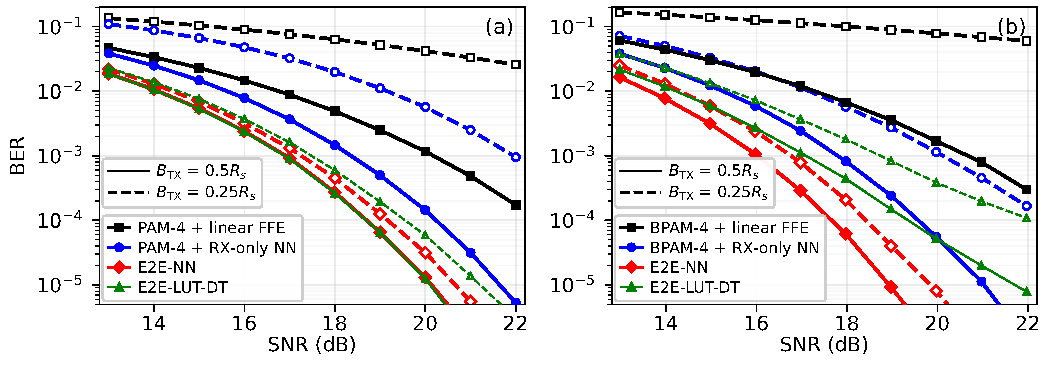}\par
	\vspace{-1mm}
	\includegraphics[width=\linewidth]{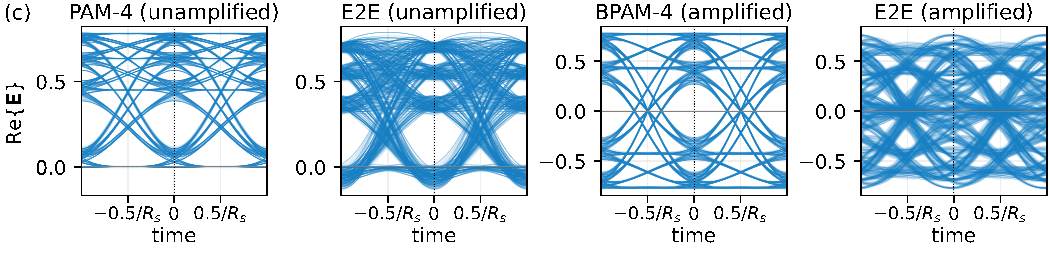}
	\vspace{-8mm}
	\caption{BER in (a) thermal- and (b) ASE-noise regime; (c) eye diagram at MZM output ($B_{\mathrm{TX}}\!=\!0.5R_s$).
	}\label{fig:results}
	\vspace{-4mm}
\end{figure}

\vspace{-2mm}
\section{Results}
\vspace{-1.5ex}

Figs.~\ref{fig:results}(a-b) compare, for the two noise regimes, E2E techniques with respect to RX-only NN or RX-side linear FFE, for two different TX bandwidths $B_\mathrm{TX}$ and chromatic dispersion index $\gamma=0.7$. 
Expressing the results in terms of normalized quantities---SNR per symbol, bandwidths normalized to $R_s$, $\gamma$---makes them applicable to arbitrary symbol rates within the assumed system model; for example, assuming a link at $R_b=200$~Gb/s (i.e., $R_s=100$~GBd), yields TX bandwidths of 50 and 25~GHz, and a fiber length of 9~km in the O-band ($\beta_2=-1$~ps$^2$/km) or 400~m in the C-band ($\beta_2=-21.7$~ps$^2$/km).
RX-side techniques are applied to PAM-4 and BPAM-4 in the thermal-noise and ASE-noise regime, respectively. In both regimes and bandwidths, E2E-NN outperforms the RX-side DSPs. In particular, in the thermal-noise regime (Fig.~\ref{fig:results}(a)), E2E-NN gains 3.3~dB and 1.5~dB at BER=$10^{-3}$ over RX-side linear FFE and RX-only NN, respectively, when $B_{\mathrm{TX}}=0.5R_s$. For the narrower bandwidth $B_{\mathrm{TX}}=0.25R_s$ (dashed lines), E2E-NN loses only 0.4~dB, showing stronger  robustness than RX-side DSPs: its gain over RX-only NN increases from 1.5~dB to 4.7~dB. Furthermore, in this regime, E2E-LUT-DT achieves the same gains with a practical low-complexity implementation. The ASE-noise regime (Fig.~\ref{fig:results}(b)) exhibits similar trends for all schemes except E2E-LUT-DT, which incurs a penalty of more than 1~dB relative to E2E-NN at BER=$10^{-3}$
due to the complexity constraint imposed during DT training (insufficient to account for the increased system memory due to oversampling).
Nevertheless, E2E-LUT-DT outperforms RX-only NN in most cases. Potential improvements through increased DT complexity and more extensive training are left for future work.

Fig.~\ref{fig:results}(c) shows the eye diagrams at the MZM output with $B_\mathrm{TX}=0.5R_s$. E2E optimization adapts the TX signal to the considered scenario without any constraint. Interestingly, the optimization converges to an almost unipolar signal in the thermal-noise regime and to a bipolar signal with ASE, confirming the intuition in \cite{secondini}. 

\begin{figure}[t]
	\centering
	\includegraphics[width=\linewidth]{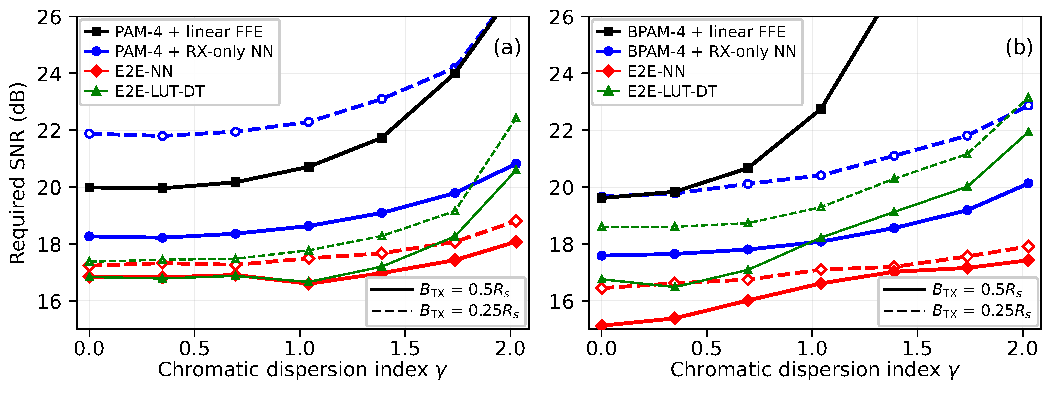}
	\vspace{-8mm}
	\caption{Required SNR at BER=$10^{-3}$ vs. dispersion index in (a) unamplified and (b) amplified case.}
	\label{fig:results2}
	\vspace{-8mm}
\end{figure}

Figs.~\ref{fig:results2}(a-b) show the SNR required at BER=$10^{-3}$ versus chromatic dispersion index $\gamma$, for the two different noise regimes. At $R_b=200$~Gb/s, the considered range $\gamma\in[0,2]$ corresponds to fiber lengths up to 25~km in the O-band and 1.2~km in the C-band.
The required SNR increases faster with $\gamma$ for the RX-side FFE (constrained by its linearity) and for the E2E-LUT-DT (constrained by a size of 2000 nodes), while it is smoother for RX-only NN and E2E-NN, which yields the best performance but with highest complexity. The gap between E2E-NN and E2E-LUT-DT can be reduced by allowing a more complex DT structure during training.

\vspace{-2mm}
\section{Conclusions}
\vspace{-1.5ex}
We have presented E2E optimization of the TX and RX DSP for a direct-detection link. The optimization automatically converges to unipolar signaling in the thermal-noise regime and bipolar signaling in the ASE-noise regime. In both regimes, E2E design outperforms RX-only NN optimization, which in turn outperforms linear FFE equalization, with larger E2E gains in the presence of dispersion and severe TX bandwidth limitations. Implementing the optimized DSP with a TX lookup table and RX decision trees eliminates additions and multiplications at inference, requires only a few kilobits of memory and an average of nine comparisons per bit, and matches the NN-based E2E performance in the thermal-noise regime. Future work will focus on improving decision-tree performance in the ASE-noise regime and validating the optimized DSP on a physical link.



\end{document}

%% file: method_figure.tex
\resizebox{\linewidth}{!}{%
\begin{tikzpicture}[x=1.1cm,y=1cm,font=\footnotesize,
  b/.style={draw,rounded corners=1.5pt,align=center,minimum height=.55cm,inner sep=3pt,fill=white},
  nn/.style={b,draw=red!65!black,fill=red!4},
  known/.style={b,draw=black!65},
  sum/.style={draw,circle,inner sep=0pt,minimum size=.22cm,font=\footnotesize},
  flow/.style={-{Stealth[length=1.4mm]},line width=.5pt}]
\draw[blue!65!black,fill=blue!4,rounded corners=3pt] (1.2,-.62) rectangle (11.9,.62);
\node[font=\footnotesize,text=blue!65!black,anchor=north east] at (5.5,-.6) {Digital surrogate};
\node[nn] (tx) at (.3,0) {TX DSP};
\node[known] (dac) at (1.75,0) {DAC};
\node[known] (htx) at (2.95,0) {$H_{\mathrm{TX}}$};
\node[known] (mzm) at (4.15,0) {MZM};
\node[known] (smf) at (5.3,0) {SMF};
\node[sum] (ase) at (6.25,0) {$+$};
\node[known] (wss) at (7.15,0) {$H_{\mathrm{opt}}$};
\node[known] (pd) at (8.25,0) {PD};
\node[sum] (th) at (9.15,0) {$+$};
\node[known] (hrx) at (10.15,0) {$H_{\mathrm{RX}}$};
\node[known] (adc) at (11.35,0) {ADC};
\node[nn] (rx) at (12.75,0) {RX DSP};
\node[nn,circle,inner sep=1pt] (bce) at (13.95,0) {Loss};
\foreach \a/\b in {tx/dac,dac/htx,htx/mzm,mzm/smf,smf/ase,ase/wss,wss/pd,pd/th,th/hrx,hrx/adc,adc/rx,rx/bce}
  \draw[flow] (\a)--(\b);
\node[font=\footnotesize,anchor=north] (asel) at (6.25,-.7) {ASE noise};
\draw[-{Implies},double,double distance=1.1pt,line width=.45pt] (asel.north)--(ase.south);
\node[font=\footnotesize,anchor=north] (thl) at (9.15,-.7) {Thermal noise};
\draw[flow] (thl.north)--(th.south);
\draw[flow,draw=red!65!black,line width=.7pt] (bce.south)--(13.95,-1.15)--(.3,-1.15)--(tx.south);
\draw[flow,draw=red!65!black,line width=.7pt] (12.75,-1.15)--(rx.south);
\node[fill=white,inner sep=1.5pt,font=\footnotesize,text=red!65!black] at (2.1,-1.15) {Gradient backpropagation};
\end{tikzpicture}}